\documentclass[10pt,prd,aps,amssymb,amsmath,tightenlines,noshowkeys, 
twocolumn]{revtex4}

\usepackage[T1]{fontenc}
\usepackage{lmodern}
\usepackage{amsmath,amssymb,mathtools}
\usepackage{tikz}
\usepackage{microtype}
\usepackage{graphicx}
\graphicspath{{upload/}{./}}

\usepackage{xcolor}
\usepackage[utf8]{inputenc}
\usepackage[english]{babel}
\usepackage{amsfonts}
\usepackage{booktabs}

\allowdisplaybreaks
\newenvironment{widetext}{}{}

\newcommand{\cL}{\ensuremath{\mathcal{L}}}

\newcommand{\cPT}{\ensuremath{\mathcal{PT}}}

\newcommand{\half}{\mbox{$\textstyle{\frac{1}{2}}$}}
\newcommand{\third}{\mbox{$\textstyle{\frac{1}{3}}$}}

\newcommand{\eighth}{\mbox{$\textstyle{\frac{1}{8}}$}}
\newcommand{\twothird}{\mbox{$\textstyle{\frac{2}{3}}$}}

\newcommand{\dd}{\,\mathrm d}
\newcommand{\FT}{\mathop{\mathrm{FT}}}

\begin{document}
\title{High-order strong-coupling analysis of $i\phi^3$ quantum field theory}
\author{Carl M.~Bender$^a$}\email{cmb@physics.wustl.edu}
\author{S.~P.~Klevansky$^b$}\email{spk@physik.uni-heidelberg.de} 
\author{Minhui Zhu$^c$}\email{minhui.zhu@anl.gov}
\affiliation{$^a$Department of Physics, Washington University, St.~Louis,
Missouri 63130, USA\\
$^b$Institut f\"ur Theoretische Physik, and Kirchhoff-Institut f\"ur Physik,\\
Universit\"at Heidelberg, 69120 Heidelberg, Germany\\
$^c$Argonne National Laboratory, Illinois 60439, USA}
\date{\today}

\begin{abstract}
This paper extends an earlier strong-coupling analysis of the massless
parity-time-symmetric $ig\phi^3$ quantum field theory. In the earlier study the
strong-coupling diagrams contributing to the ground-state energy in
one-dimensional spacetime were calculated to fourth order in powers of $1/g$. 
In the current study, by automating the generation and evaluation of strong-coupling 
diagrams, we obtain the series through {\it ninth} order for arbitrary spacetime dimension $D$. 
This strong-coupling analysis gives highly accurate results that are sharpened even 
more by Richardson extrapolation: For $g=1$ in $D=1$ it gives $g\,dE/dg=0.19674...$, 
which is extremely close to the exact numerical value $0.19663...$. The strong-coupling 
series for $D=2$, 3, and 4 appears to converge, but at $D=5$ it shows signs of instability, 
perhaps because the theory becomes nonrenormalizable when $D>6$. Second, the mass gap in $D=1$
is obtained from the Fourier-transformed two-point connected Euclidean Green's
function $G_2(x,y)$. The number of nonzero two-point graphs grows from 2 at one
internal line to 52141 at nine internal lines when $m=0$. The mass gap is
extracted from the infrared inverse propagator and its derivative. Diagrams up
to six internal lines give five continuum approximants and an iterated Shanks
transformation in $D=1$ gives $M=1.25503$; compared with the exact Schrödinger
value $M=1.25543...$ the relative error is 0.03\%.
\end{abstract}

\maketitle

\section{Introduction}\label{s1}
A quantum-field-theoretic Lagrangian (or Hamiltonian) typically consists of two
parts: (i) a quartic or bilinear kinematic term that describes freely moving,
noninteracting particles, and (ii) a cubic or quartic term that describes the
interactions of these particles. Early studies treated the interaction term as a
{\it perturbation} of the kinematic term and perturbation series in powers of a
coupling constant were obtained. These weak-coupling series are {\it divergent}
because the interaction term is a {\it singular perturbation} \cite{R1} of the
kinematic term (it contains powers of the fields that are higher than
quadratic). Moreover, the Feynman integrals needed to calculate individual
terms in a weak-coupling series involve difficult loop integrals. These
integrals are usually divergent and must be renormalized. Worse yet, these
integrals can almost never be evaluated in closed form. This is because the
propagator in momentum space has the form $1/(p^2+m^2)$ and in coordinate space 
is a Bessel function. Thus, these multiple integrals must be evaluated
numerically.

Strong-coupling perturbation theory treats the coupling constant as a large
parameter and the kinematic part of the Lagrangian as a perturbation of the
interaction. This is called an {\it ultralocal} approximation because the
unperturbed theory resides at just one point on a $D$-dimensional spacetime
lattice and order-by-order in the strong-coupling expansion the physical system
expands and occupies more and more lattice points. This expansion is a
{\it convergent} graphical perturbation series.

Strong-coupling perturbation theory is complementary to weak-coupling
perturbation theory but the {\it order} of a strong-coupling graph is the
number of internal lines; the order of a weak-coupling graph is the number of
vertices. Thus, in each order of perturbation theory the number of
strong-coupling graphs is much larger than the number of weak-coupling graphs.
However, while it is difficult to calculate weak-coupling graphs, every
strong-coupling graph can be evaluated {\it exactly and in closed form} in any
spacetime dimension $D$ because it is nothing more than a {\it finite sum of
rational numbers.} This is because in momentum space a line in a graph has the
form $p^2+m^2$, which is a combination of discrete delta functions on a
spacetime lattice. Thus, every graph in a strong-coupling expansion is a
rational number.

We emphasize that while it is difficult to evaluate weak-coupling graphs
accurately, all strong-coupling graphs can be evaluated exactly because they
require only integer arithmetic. Although there are many strong-coupling graphs,
computers are well suited to perform such calculations to extremely high order.
Also, graphical renormalization is replaced by the much easier
procedure of extrapolating to the continuum. In this paper we perform high-order 
strong-coupling graphical calculations in quantum field theory by automating the procedure.
We illustrate the procedure using a cubic parity-time-symmetric
($\cal PT$-symmetric) model field theory.

\subsection{$\cal PT$-symmetric quantum theory}
In conventional quantum theory the Hamiltonian $H$ is Hermitian; that is, $H$
obeys the symmetry condition $H=H^\dag$, where $\dag$ performs combined matrix
transposition and complex conjugation. This condition ensures that the
eigenvalues of $H$ are real and that the time evolution defined by $H$ is
unitary (probability conserving). However, Hermiticity is a formal
mathematical and not a physically intuitive condition. Hermiticity is sufficient
but not necessary for spectral reality and unitarity.

In 1998 it was shown that a non-Hermitian Hamiltonian {\it may} have an
entirely real spectrum if it is ${\cal PT}$ symmetric; that is, invariant under
combined spatial reflection ${\cal P}$ and time reversal ${\cal T}$: $[H,{\cal
PT}]=0$. For example, the eigenvalues of the ${\cal PT}$-symmetric Hamiltonian 
\begin{equation}
H=p^2+x^2(ix)^\varepsilon
\label{e01}
\end{equation}
are all real if $\varepsilon\geq0$ but some eigenvalues are complex if
$\varepsilon<0$~\cite{R2,R3,R4,R5}. 

A ${\cal PT}$-symmetric Hamiltonian whose eigenvalues are all real defines {\it
unitary time evolution}~\cite{R6}, where the unitary condition is $H=H^{\cal
CPT}$. Here, the operator $\cal{CPT}$ replaces $\dag$ in conventional quantum
mechanics, where $\cal{C}$ is a linear operator satisfying
$$[\mathcal{C},H]=0,\quad [\mathcal{C},\mathcal{PT}]=0,\quad
\mathcal{C}^2=1.$$
Hermiticity is a {\it mathematical} constraint; $\cal{PT}$ symmetry is a weaker
{\it physical} constraint that allows one to construct new physically acceptable
quantum-mechanical theories. This paper examines the special case $\varepsilon=
1$ in (\ref{e01}), both in quantum mechanics $H=p^2+ix^3$ and in cubic 
pseudoscalar $i\phi^3$ quantum field theory.

In quantum mechanics the parity operator ${\cal P}$ inverts spatial coordinates
$x\to-x$, $p\to-p$ and the time-reversal operator ${\cal T}$ reverses the
direction of time $t\to-t$, so $p\to-p$; ${\cal T}$ also replaces $i\to-i$. The
$\cal{PT}$ operator leaves a $\cal{PT}$-symmetric Hamiltonian invariant even if
the Hamiltonian is not invariant under $\cal{P}$ or $\cal{T}$ separately.
${\cal PT}$-symmetric Hamiltonians often exhibit a transition called the ${\cal
PT}$ {\it phase transition}: In the {\it unbroken phase} all energy eigenvalues
are real; in the {\it broken phase} the eigenvalues are partly real and partly
complex, and the complex energies come in complex-conjugate pairs.

The first experimental study of a $\cal PT$-symmetric system was done in the field
of optics. Since then $\cal PT$ symmetry has found applications in photonics,
acoustics, topological matter, and many other areas of research (see
\cite{RRA,RRB,RRC,RRD,RRE,RRF} and references therein).  

\subsection{Previous work on the $i\phi^3$ Hamiltonian}
$\cal{PT}$-symmetric quantum mechanics generalizes naturally to $\cal{PT}$-symmetric
quantum field theory \cite{R7,R8,R9}. In an earlier paper we extended the
strong-coupling formalism originally developed for Hermitian $\phi^4$ quantum field
theory \cite{R10} to the one-dimensional $\cPT$-symmetric $i\phi^3$
quantum-mechanical theory~\cite{R11} defined by
\begin{equation}
\cL=\half{\dot\phi}^2+\half m^2\phi^2+\third ig\phi^3\,.
\label{e02}
\end{equation}
The strong-coupling expansion of the ground-state energy is easy to calculate
in $D=0$, but in $D=1$ it is only determined up to an additive constant. Thus,
in $D=1$ we calculated the {\it derivative} of the ground-state energy with
respect to $g$ by using the identity
\begin{equation}
3\frac{\dd E}{\dd g}=i\left[G_1^3(x)+3G_1(x)G_2(x,x)+G_3(x,x,x)\right]\,.
\label{e03}
\end{equation}
This identity, which holds only for the cubic theory, eliminates the additive
constant. (Table~\ref{t1} gives the number of graphs up to ninth order for
$G_1$, $G_2$, and $G_3$.)

If $D\geq1$, the strong-coupling expansion requires a {\it regulator}. We
introduce a lattice with spacing $a$ and recover the continuum theory by
extrapolating $a\to0$ at fixed $g$. This extrapolation uses the off-diagonal
Pad\'e procedure described in \cite{R11}. In \cite{R11} the first
{\it three} approximants were obtained for $D=1$. In this paper the third
approximant was found to differ from the exact $D=1$ value by $7.3\%$. 
However, in the current paper we automate the calculation to go to much 
higher order in perturbation theory and we extend our work to higher dimensions. 
In ninth order the error in $D=1$ decreases to $0.06$\% after Richardson 
extrapolation. Table~\ref{t1} shows that the number of nonzero graphs for 
the {\it massless} theory is much smaller than for the massive theory.

\begin{table*}[t!]
\centering
\caption{Number of connected nonvanishing graphs for $m=0$ $/$ number of 
connected nonvanishing graphs for $m\neq0$ as a function of the number of
internal lines at each internal-line order.}
\label{t1}
\resizebox{\textwidth}{!}{
\begin{ruledtabular}
\begin{tabular}{lllllllllll}
& 0 lines & 1 line & 2 lines & 3 lines & 4 lines & 5 lines & 6 lines & 7
lines & 8 lines & 9 lines \\
\hline
$G_1$ & 1/1 & 1/2 & 2/6 & 5/20 & 14/74 & 43/289 & 148/1203 & 540/5221 &
2125/23623 & 8836/110655 \\
$G_2$ & 1/1 & 2/3 & 5/10 & 15/39 & 49/161 & 174/709 & 668/3267 & 2712/15645 &
11632/77388 & 52141/393830 \\
$G_3$ & 1/1 & 2/3 & 7/13 & 26/59 & 101/281 & 415/1388 & 1803/7104 & 8093/37227
& 37765/199817 & 181982/1094881\\
\end{tabular}
\end{ruledtabular}}
\end{table*}

This paper reports two extensions of our earlier work: First, we 
calculate the strong-coupling expansion of $dE/dg$ to {\it nine} internal lines in $D=1$, 2, 3, 4, and 5 spacetime dimensions. 
Second, we Fourier transform the connected two-point Green's function to find the renormalized mass. 
For this calculation our numerical results include diagrams up to six internal lines.

\section{Strong-coupling series for $i\phi^3$}\label{s2}
This section describes our strong-coupling calculations in $i\phi^3$ theory. In
$D=0$ the strong-coupling expansion of the vacuum functional 
\begin{equation}
Z[J]=mN\textstyle{\int_C} d\phi\,\exp\left(-\half m^2\phi^2-\third ig\phi^3-J
\phi\right)
\label{e04}
\end{equation}
is derived by rewriting (\ref{e04}) as
\begin{equation}
Z[J]=N_{\rm strong}\exp\textstyle{\left(-\frac{m^2}{2}\frac{\partial^2}
{\partial J^2}\right)\int_C}\dd\phi\,e^{-\frac{i}{3}g\phi^3-J\phi}.
\label{e05}
\end{equation}
We extract the $n$-point vertex amplitudes $\lambda_n$ (apart from a
source-independent normalization) by expanding (\ref{e05}) as $\exp\left(
\sum_1^\infty\lambda_n J^n/n!\right)$. The local connected cumulants are
therefore $\lambda_n=g^{-n/3}L_n$. The first five $L_n$ are 
\begin{eqnarray}
\!\!\!L_1\!&=&\!2\pi i\, 3^{-1/6}\,\Gamma^{-2}(\third),\quad
L_2\!=\!4\pi^2 3^{-1/3}\,\Gamma^{-4}(\third),\nonumber\\
\!\!\!L_3\!&=& \! i-16\pi^3i\,3^{-1/2}\,\Gamma^{-6}(\third),\nonumber \\
\!\!\!L_4\!&=& \!4\pi\,3^{-1/6}\,\Gamma^{-2}(\third)
-32\pi^4\,3^{1/3}\,\Gamma^{-8}(\third), \,\,\,\,\nonumber\\
\!\!\!L_5\!&=&\!-\,40\pi^2 i\,3^{-1/3}\,\Gamma^{-4}(\third)
+256\pi^5 i \,3^{1/6}\,\Gamma^{-10}(\third). \label{e06}
\end{eqnarray}

In higher dimensions (\ref{e04}) becomes the vacuum functional
\begin{equation}
\label{e07}
\begin{aligned}
Z[J] &= \int \mathcal{D}\phi \, \exp \Big\{ \!- \! \int dx \Big[ \tfrac{1}{2}[\phi'(x)]^2 \\
&\quad+\tfrac{1}{2}m^2\phi^2(x)+\tfrac{1}{3} ig\phi^3(x)+J(x)\phi(x)\Big]\Big\}.
\end{aligned}
\end{equation}
The vertex amplitudes now have the generalized form
\begin{equation}
\lambda_n=g^{-n/3}[\delta(0)]^{1-2n/3}L_n
\label{e08}
\end{equation}
with $L_n$ given in (\ref{e06}). Internal lines in the graphical expansion
represent the negative inverse two-point function
$$D(x,y)=G_0^{-1}(x,y)=-\delta''(x-y)+m^2\delta(x-y).$$
Each external line joining an external point to an internal vertex contributes
$-\delta(x-t)$.

\section{Nine-line evaluation of $dE/dg$}\label{s3}
We extend the strong-coupling calculation in \cite{R11} by evaluating the 
expansions of $G_1(x)$, $G_2(x,x)$, and $G_3(x,x,x)$ to {\it nine} internal lines.
For the massless case $m=0$, we automate the graphical expansion by expressing 
the graphical rules algebraically, provide a computational framework to generate 
all distinct graphs, determine their symmetry numbers, and evaluate the 
corresponding lattice sums. The resulting Green's functions expressed in 
terms of the vertex amplitudes $\lambda_n$ are available in the GitHub 
Repository~\cite{CodeRepo}.

We use (\ref{e03}) to evaluate $dE/dg$: We introduce a spatial lattice by setting
$x=ma$ and $y=na$. Thus, on a one-dimensional lattice $\delta(x-y)$ becomes
$\frac{1}{a}\delta_{m,n}$ and $D(x-y)$ is replaced by
\begin{equation}
D_{m,n}=a^{-3}\left(2\delta_{m,n}-\delta_{m+1,n}-\delta_{m,n+1}\right).
\label{e09}
\end{equation}

Summing the contributions from zero through nine internal lines then gives
\begin{eqnarray}
3g\frac{dE}{dg} &=& a^{-1}\left[1-a_1g^{-2/3}a^{-5/3} +b_1g^{-4/3}a^{-10/3}\right.
\nonumber\\
&& \qquad \left. -c_1g^{-2}a^{-5} +... \right],
\label{e10}
\end{eqnarray}
where the numerical values of the nine coefficients are 
\begin{align}
a_1& =1.06291\dots, \quad b_1 =1.22136\dots, \quad c_1 =1.35290\dots, \nonumber\\
d_1& =1.46475\dots, \quad e_1 =1.58448\dots, \quad f_1 =1.73544\dots, \nonumber\\
g_1& =1.92473\dots, \quad h_1 =2.13970\dots, \quad i_1 =2.35095\dots. \nonumber
\end{align}

To obtain the continuum limit we rewrite (\ref{e10}) in terms of the dimensionless
variable $\xi=g^{-2/3}a^{-5/3}$. The limit $a\to0$ ($g$ fixed) corresponds to
$\xi\to\infty$. Thus, we must {\it extrapolate} the resulting series
\begin{equation}
3g\frac{dE}{dg} =g^{2/5}\xi^{3/5}( 1-a_1\xi+b_1\xi^2-c_1\xi^3 +...)
\label{e11}
\end{equation}
to $\xi=\infty$ with $g$ held fixed rather than simply evaluating the series at $a=0$.

\begin{figure}[h]
\includegraphics[width=0.98\columnwidth]{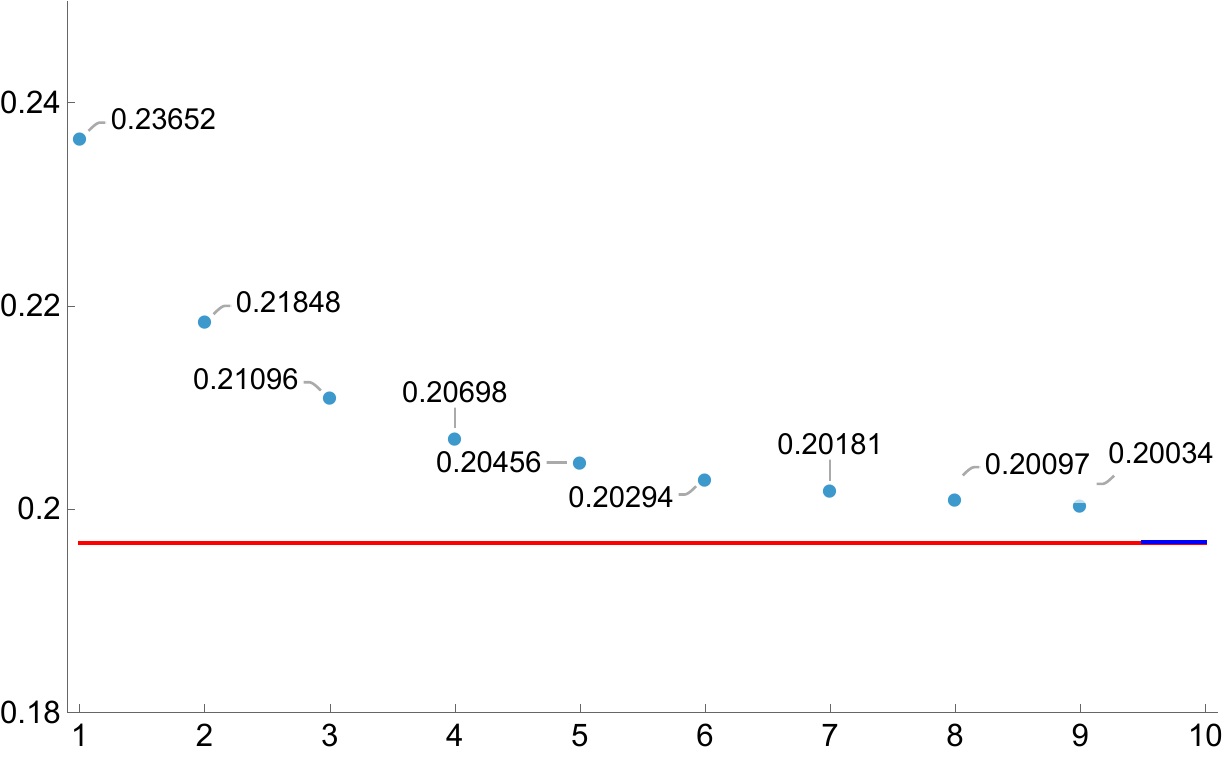}
\caption{Strong-coupling approximants to $g\,dE/dg$ for $D=1$ and $m=0$. The red
line is the exact value $0.19663\ldots$; Richardson extrapolation gives
$0.19674\ldots$ (blue line).}
\label{F1}
\end{figure}

Figure~\ref{F1} plots the first nine approximants to $g\,dE/dg$ at $g=1$. The
ninth approximant differs from the exact value $0.19663\ldots$ by $1.89\%$, but
Richardson extrapolation gives $0.19674\ldots$, reducing the relative error to
$0.06\%$.  

\section{Higher dimensions}\label{s4}
Strong-coupling graphs look the same in all dimensions; only the lattice sums
and line amplitude depend on $D$,
\begin{equation}
\delta({\bf x}-{\bf y})\longrightarrow a^{-D}\delta_{{\bf m},{\bf n}},
\label{e12}
\end{equation}
and (\ref{e09}) generalizes to
$$D_{{\bf m},{\bf n}}=\frac1{a^{D+2}}\Bigg[2D\delta_{{\bf m},{\bf n}}
-\sum_{\mu=1}^D(\delta_{{\bf m}+\hat e_\mu,{\bf n}}+\delta_{{\bf m}-
\hat e_\mu,{\bf n}})\Bigg].$$
Thus, only the lattice evaluation of $G_1$, $G_2$, and $G_3$ changes with
dimension $D$.

\begin{figure}[h]
\includegraphics[width=0.8\columnwidth]{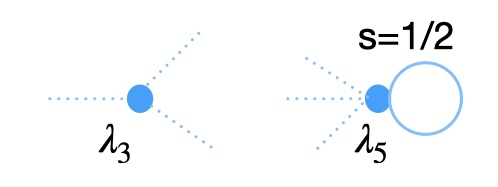}
\caption{Leading diagram in the series for $G_3$ (left) and one single-line diagram
(right).}
\label{F2}
\end{figure}

The dimensional scaling can be read from the combination
$$\left[G_1^3({\bf x})+3G_1({\bf x})G_2({\bf x};{\bf x})+G_3({\bf x};{\bf x};
{\bf x})\right],$$
which appears on the right side of the $D$-dimensional version of (\ref{e03}). It
is sufficient to consider only the zero-line and one-line contributions to $G_3$ that
are shown in Fig.~\ref{F2}. Using the scaling of $\lambda_n$ in (\ref{e08}) and
the lattice representation of $\delta(0)$ in (\ref{e12}), we obtain
$$G_3^{(0)}=-g^{-1}a^{-D}L_3$$
for the zeroth-order term, and
$$G_3^{(1)}=D g^{-5/3} a^{-2D/3 -2}L_5$$
for the single-line term depicted in Fig.~\ref{F2}.

These terms imply that the dimensional scaling of (\ref{e10}) is
\begin{equation}
3g \frac{dE}{dg} \!=\!a^{-D}(1-a_Dg^{-2/3}a^{-2+D/3}+ ... ),
\label{e13}
\end{equation}
with coefficients $a_D,\,b_D,\,c_D,\,\ldots$\,. The corresponding dimensionless
expansion variable is $\xi_D=g^{-2/3}a^{-2+D/3}$. Thus,
\begin{equation}
a^{-1}=\xi_D^{3/({6-D})} g^{2/({6-D})}\,.
\label{e14}
\end{equation}
We recover the leading coefficient of the series (\ref{e11}) when $D=1$.

\begin{figure}[h]
\includegraphics[width=0.98\columnwidth]{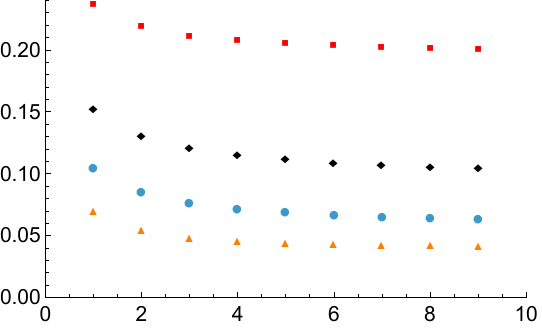}
\caption{First 9 approximants to $g\,d\mathcal E/dg$ at $g=1$ for $D=1$ (squares), $D=2$
(diamonds), $D=3$ (dots) and $D=4$ (triangles).}
\label{F3}
\end{figure}

Equation~(\ref{e13}) shows that $E$ is an energy per unit spatial volume.
Therefore, we define the total energy in one lattice cell as ${\cal E}=a^{D-1}E$,
which satisfies
$$3g\frac{d{\cal{E}} }{dg}\!=\!a^{-1}\left(1-a_Dg^{-2/3}a^{-2+D/3}+...\right)\,.$$
Then, using (\ref{e14}), we obtain the final form
$$3g\frac{d{\cal{E}}}{dg}=g^{2/({6-D})}\xi_D^{3/({6-D})}
(1-a_D\xi_D+b_D\xi_D^2-c_D\xi_D^3+...).$$
The scaling variable becomes singular at $D=6$ because $D=6$ is the critical
dimension in a cubic quantum field theory. Following the same extrapolation 
procedure as in $D=1$ gives convergent sequences for $D=2,3,4$, as shown 
in Fig.~\ref{F3}. At $D=5$, the sequence grows and eventually becomes complex, 
signaling instability in this approximation. (The numerical values of the coefficients 
$a_D, b_D, c_D...$ are given in the Appendix for $D=2,3,4,5$.)

We conclude that in $D=1$ the energy-derivative calculation is highly accurate and
that when $D>1$ this technique is computationally tractable, even though the
vacuum energy is not an observable. In the next section we show how to extract a
physical energy difference from the Fourier-transformed two-point function.

\section{Mass calculation using $G_2$}\label{s5}
The poles of the connected two-point Green's function in momentum space yield
energy {\it differences}, which are measurable. We thus investigate the
strong-coupling expansion of this Green's function. We focus on $D=1$ because we
can compare our results with the numerical solution of the Schr\"odinger equation.
The calculations in this section are simpler than those in the previous section
because only one function, namely $G_2(x,y)$, and its Fourier transform
${\widehat G}_{2}(p)$ are required. However, $G_2(x,y)$ must be known at {\it
different} values of its arguments. 
 
Assuming that the connected Euclidean two-point Green's function in momentum space
is dominated at small momenta by an isolated massive state, its continuum
infrared form is ${\widehat G}_{2}(p)=Z/(p^2+M^2)+R(p^2)$, where $M$ is the
renormalized mass, $Z$ is the pole residue, and $R$ is regular at $p^2=0$. In the
single-pole approximation used below we neglect $R(p^2)$. We invert the resulting
pole form and get ${\widehat G}_{2}^{-1}(p)=(M^2+p^2)/Z$. Thus, $Z^{-1}=
\frac{\partial}{\partial p^2}\widehat G_2^{-1}(p)\big\vert_{p^2=0}$ and we 
calculate the mass $M$:
\begin{equation}
M^2=\widehat G_2^{-1}(0)\Big/ 
\frac{\partial {\widehat G}_2^{-1}(p)} {\partial p^2}\Big\vert_{p^2=0}\,.
\label{e15}
\end{equation}

An exactly momentum-independent background added to $\widehat G_2(p)$ would
invalidate this result. Therefore, (\ref{e15}) tests the infrared single-pole
description. Higher derivatives of the series may be used to test this
assumption.
 
\subsection{Strong-coupling expansion of $G_2(x,y)$}

\begin{figure*}[t]
\includegraphics[width=0.98\textwidth]{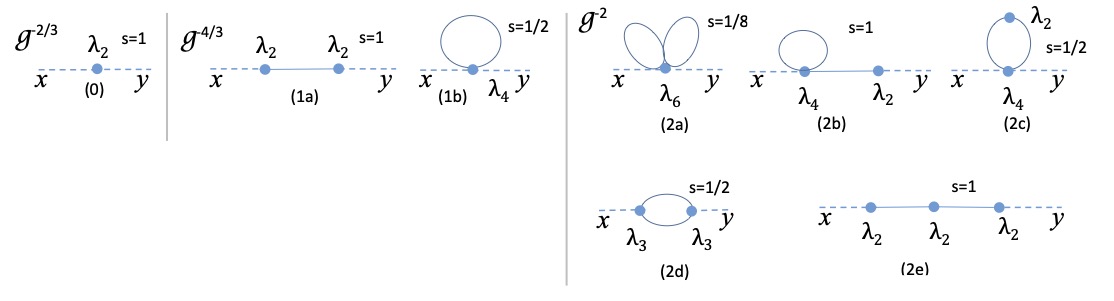}
\caption{Nonvanishing contributions to $G_2(x,y)$ with zero, one, and two
internal lines. Internal lines are solid and external lines are dashed. There is
one term proportional to $g^{-2/3}$, two proportional to $g^{-4/3}$, and five
proportional to $g^{-2}$ (see also Table~\ref{t1}).}
\label{F4}
\end{figure*}

Figure~\ref{F4} shows the terms that contribute to the graphical expansion for
$G_2(x,y)$ at $m=0$ up to two lines. Using the graphical rules and denoting
the partial sum of graphs containing $n$ lines as $G_2^{(n)}(x,y)$, we obtain
$$G_2(x,y)=G_2^{(0)}(x,y)+G_2^{(1)}(x,y)+G_2^{(2)}(x,y)+\cdots,$$
where
\begin{eqnarray}
&& G_2^{(0)}(x,y)=\lambda_2\delta(x-y),\nonumber \\
&&G_2^{(1)}(x,y)=-\lambda_2^2D(x,y) -\half\lambda_4D(0)\delta(x-y) \nonumber \\
&&G_2^{(2)}(x,y)=\eighth\lambda_6[D(0)]^2\delta(x-y)+\lambda_2\lambda_4D(0)
D(x,y) \nonumber\\
&&\qquad \qquad \quad +\frac12\lambda_3^2[D(x,y)]^2
+\lambda_2^3\int\!\dd t\,D(x,t)D(t,y)
\nonumber \\
&&\qquad \qquad \quad +\half\lambda_2\lambda_4\delta(x-y) \int\!\dd t\,[D(x,t)]^2 .\nonumber
\end{eqnarray}

The next term, obtained from the 15 nonvanishing three-line graphs shown
in Fig.~\ref{F5}, is

\begin{widetext}

\begin{eqnarray}
G_2^{(3)}(x,y) &=& -\frac1{48}\lambda_8[D(0)]^3\delta(x-y) -\frac14\lambda_2
\lambda_6[D(0)]^2D(x,y)-\frac14\lambda_2\lambda_6D(0)\delta(x-y)
\int\!\dd t\,[D(x,t)]^2 \label{e16} \\
&& -\frac12\lambda_3\lambda_5D(0)[D(x,y)]^2-\frac16\lambda_3\lambda_5\delta(x-y)
\int\!\dd t\,[D(x,t)]^3-\frac16\lambda_4^2[D(x,y)]^3-\frac14\lambda_4^2[D(0)]^2D
(x,y) \nonumber \\
&& -\frac14\lambda_4^2\int\!\dd t\,[D(x,t)]^2D(t,t)\delta(x-y) -\lambda_2^2
\lambda_4D(0) \int\!\dd t\,D(x,t)D(t,y) -\lambda_2^2\lambda_4D(x,y) \int\!\dd
t\,[D(x,t)]^2 \nonumber \\
&&-\frac12\lambda_2^2\lambda_4\delta(x-y)\int\!\dd t_1\dd t_2\,D(x,t_1)D(t_1,t_2)
D(t_2,x) -\frac12\lambda_2^2\lambda_4\int\!\dd t\, D(x,t)D(t,t)D(t,y) \nonumber \\
&&-\lambda_2^4\int\!\dd t_1\dd t_2\, D(x,t_1)D(t_1,t_2)D(t_2,y)
-\lambda_3^2\lambda_2D(x,y) \int\!\dd t\,D(x,t)D(t,y) 
-\lambda_2\lambda_3^2\int\!\dd t\, D(x,t)[D(t,y)]^2. \nonumber
\end{eqnarray}

\begin{figure*}[t]
\centering
\includegraphics[width=0.98\textwidth]{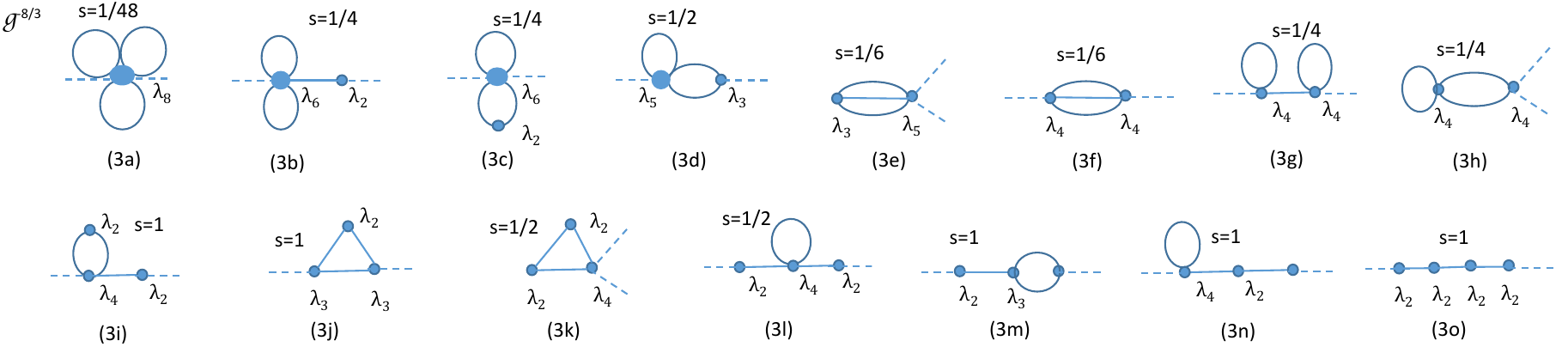}
\caption{All nonzero three-line strong-coupling graphs contributing to the
massless two-point Green's function $G_2(x,y)$.}
\label{F5}
\end{figure*}

\end{widetext}

The explicit analytic presentation is restricted to third order. However, the
computer-algebra and numerical calculation used for the mass series includes
every nonvanishing graph through sixth order.

\subsection{Fourier transform on the lattice}
We use the free-theory inverse propagator at $m=0$  and drop the subscript
$0$
$$G^{-1}(x,y)=D(x,y)=-\partial_x^2\delta(x-y),$$ 
whose Fourier transform is ${\widehat D}(p)=p^2$. Again, we use a
spatial lattice and use the discrete form in (\ref{e09}).

The lattice Fourier pair is
$$\widehat F(p)=a\sum_{r\in\mathbb Z}e^{-ipar}F_r, \quad
F_r=\int_{-\pi/a}^{\pi/a}\frac{\dd p}{2\pi} e^{ipar}\widehat F(p).$$
The factor $a$ is essential for matching the continuum normalization. For a
lattice plane wave $\phi_n=e^{ipna}$,
the action of the kernel is
\begin{eqnarray}
a\sum_nD_{mn}\phi_n
&=& \frac{1}{a^2} \left[2e^{ipma}-e^{ip(m+1)a}-e^{ip(m-1)a}\right]\nonumber\\
&=&\frac{e^{ipma}}{a^2} \left(2-e^{ipa}-e^{-ipa}\right).\nonumber
\end{eqnarray}
Thus, the Fourier transform of the inverse free propagator on the lattice is
$${\widehat D}(p)=\frac{1}{a^2}\left(2-e^{ipa}-e^{-ipa}\right) 
=\frac{4}{a^2}\sin^2\left(\frac{pa}{2}\right).$$
Defining $s=\sin^2(pa/2)$, we set ${\widehat D}(p)=4s/a^2$.

We extract the continuum limit at small $a$, $\sin(pa/2)=pa/2+\rm{O}(a^3)$, so
$4 a^{-2} \sin^2(pa/2)=p^2+{\rm{O}}(a^2p^4)$. Hence,
$$D_{\rm lattice}(p)\xrightarrow[a\to0]{}p^2=D_{\rm continuum}(p).$$
Moreover,
$$s=\frac{a^2p^2}{4}+{\rm{O}}(a^4p^4),\qquad\left.\frac{\partial}{\partial p^2}
\right|_{p^2=0}=\frac{a^2}{4}\left.\frac{\partial}{\partial s}\right|_{s=0}.$$
Thus, we implement (\ref{e15}) directly in the half-angle variable as
\begin{equation}
M^2=4a^{-2}\widehat G_2^{-1}(s)\big/\partial_s\widehat G_{2}^{-1}(s)
\big\vert_{s=0}.
\label{e17}
\end{equation}

To display the graph polynomials compactly we define the dimensionless lattice
kernel
$${\cal D}_{mn}=a^3D_{mn}=2\delta_{mn}-\delta_{m+1,n}-\delta_{m,n+1}.$$
We restore the powers of $a$ associated with $D$, the lattice sums, and the external
deltas after evaluating each dimensionless graph. (In the
following formulas $D$ denotes $\cal{D}$ only for this intermediate
dimensionless evaluation.) The required Fourier transforms are
\begin{align*}
[D(x,y)]^2
&\longrightarrow (D_{mn})^2=4\delta_{mn}+\delta_{m,n+1}+\delta_{m+1,n},\\
\FT\{[D(x,y)]^2\}
&=4+2\cos(pa)=6-4s,\\[0.5em]
[D(x,y)]^3 &\longrightarrow (D_{mn})^3=8\delta_{mn}-\delta_{m,n+1}
-\delta_{m+1,n},\\
\FT\{[D(x,y)]^3\}
&=8-2\cos(pa)=6+4s.
\end{align*}

For the convolution and local contraction terms, we get
$$\FT\!\left\{\int\dd t\,D(x,t)D(t,y)\right\}=16s^2,$$
and
$$\FT\!\left\{\int\dd t\,D(x,t)[D(t,y)]^2\right\} =24s-16s^2.$$

The products associated with triangular topologies are
$$\FT\!\left\{D(x,y)\int\dd t\, D(x,t)D(t,y)\right\}=20-16s.$$
The closed triangular contraction then gives
$$\FT\!\left\{\delta(x-y)\int\dd t_1\dd t_2\, D(x,t_1)D(t_1,t_2)D(t_2,x)
\right\}=20.$$

\begin{widetext}

\subsection{Third-order expression for $\widehat G_2(p)$}
Collecting like terms for the Fourier transform of (\ref{e16}) yields
\begin{eqnarray}
{\widehat G}_2(p)\!&=&\lambda_2-4\lambda_2^2s-\lambda_4 +\frac12\lambda_6
+\lambda_2\lambda_4(3+8s)+\lambda_3^2(3-2s)+16\lambda_2^3s^2
-\frac16\lambda_8 -\lambda_2\lambda_6(3+4s) -\lambda_3\lambda_5(7-4s) \nonumber\\
&& -\lambda_4^2(4+14s/3)-\lambda_2^2\lambda_4(10+24s+48s^2) -64\lambda_2^4s^3
-\lambda_2\lambda_3^2(20+8s-16s^2).
\label{e18}
\end{eqnarray}

In one dimension the vertices take the scaling form given in (\ref{e08}) with
$L_n$ given by (\ref{e06}). Again, we introduce the dimensionless expansion
variable $\xi=g^{-2/3}a^{-5/3}$ and restore the powers of $a$,  so (\ref{e18})
becomes
\begin{eqnarray}
{\widehat G}_2(p)\!&=&\!g^{-\twothird}a^{\third}\Bigg\{L_2-\xi\big(L_4+4L_2^2s
\big) +\xi^2\left[\frac12 L_6+L_2L_4(3+8s)+L_3^2(3-2s)+16L_2^3s^2\right]
-\xi^3\left[\frac16 L_8+L_2L_6(3+4s)\right.\nonumber\\
&&\!\!\!\!\!\!\!\!\!\!\!\!\!\!
\left. +L_3L_5(7-4s) +L_4^2\left(4+\frac{14}{3}s\right)
+L_2^2L_4(10+24s+48s^2)+64L_2^4s^3+L_2L_3^2(20+8s-16s^2)\right]\Bigg\}.\nonumber
\end{eqnarray}

\end{widetext}

\section{Continuum mass series}\label{s6}
We invert the Fourier transformed two-point function and differentiate it at
$s=0$. This allows us to use (\ref{e17}) to evaluate $M^2$. The series for $M^2$ is
\begin{equation}
M^2=g^{4/5}L_2^{-1}\xi^{1/5} \left(1+t_1\xi+t_2\xi^2+\cdots\right).
\label{e19}
\end{equation}
The analytic three-line result determines the series through $O(\xi^2)$. The
numerical evaluation through six internal lines yields five correction
coefficients:
\begin{align}
t_1&=-0.355\,583\,986\ldots, &
t_2&= 0.243\,869\,188\ldots,\nonumber\\
t_3&=-0.090\,686\,274\ldots, &
t_4&=-0.163\,119\,185,\nonumber\\
t_5&= 0.572\,812\,937.&&
\nonumber
\end{align}
The continuum limit $a\to0$ at fixed $g$ corresponds to the limit
$\xi\to\infty$. Following the Pad\'e extrapolation described in
\cite{R11}, we obtain the first two approximants to
$\xi^{1/5}(1+t_1\xi+t_2\xi^2+\cdots)$:
\begin{align}
q_1&=\left(-5t_1\right)^{-1/5}=0.89128\ldots, \nonumber \\
q_2&=\left[5(11t_1^2-2t_2)\right]^{-1/10}=0.86006\ldots. \nonumber
\end{align}
Together with (\ref{e19}) and (\ref{e06}), give
$M_1=1.295\,014$ and $M_2=1.272\,127$ in units with $g=1$.

\section{Numerical results}\label{s7}

\begin{figure}[t]
\includegraphics[width=\columnwidth]{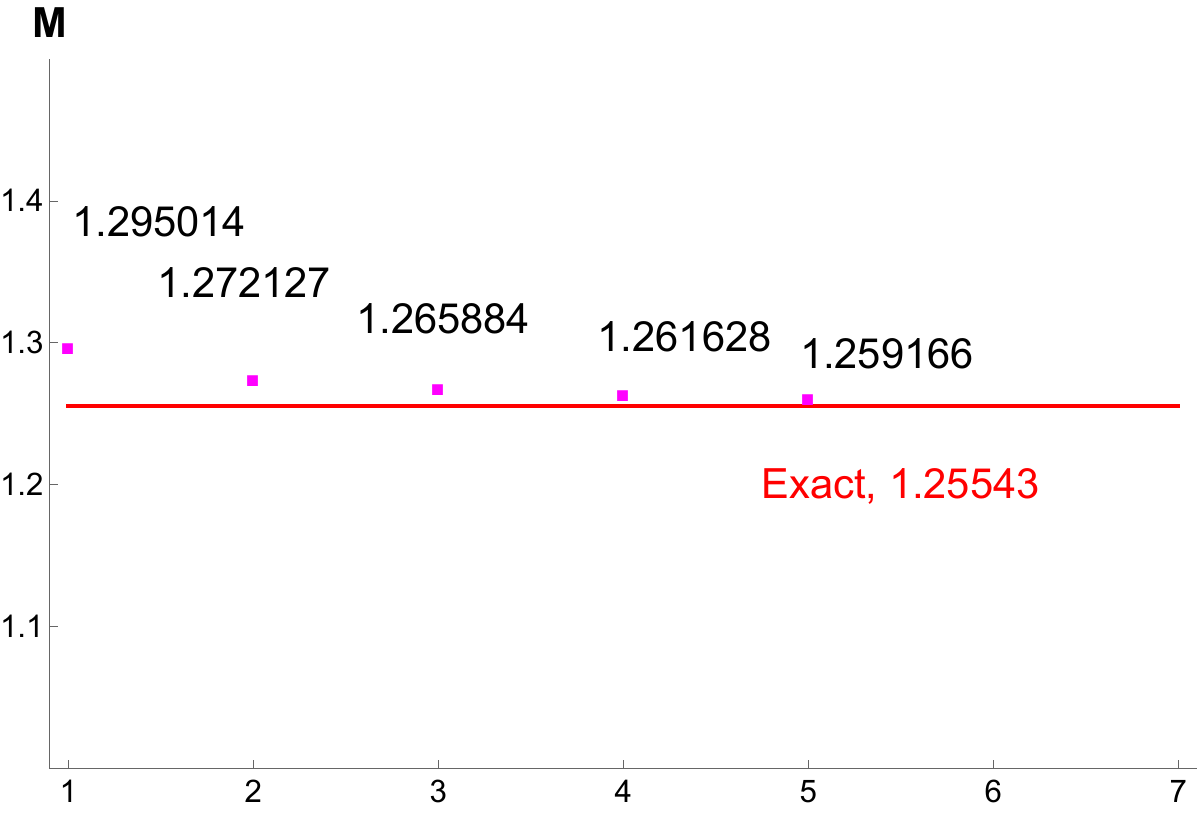}
\caption{First five strong-coupling approximants to the mass gap $M=E_1-E_0$ for
the massless theory in $D=1$ for $g=1$. The horizontal line is the
value obtained by solving the Schr\"odinger equation numerically.}
\label{F6}
\end{figure}

Figure~\ref{F6} compares the first five approximants with the value obtained
from a numerical solution of the one-dimensional Schr\"odinger equation. For
$m=0$ and $g=1$, the two lowest energies are $E_0=0.491\,577\,087\ldots$ and
$E_1=1.747\,003\,782\ldots$, so
$$ M_{\rm exact}=E_1-E_0=1.255\,426\,695\ldots.$$
The sequence approaches this value monotonically. Applying the iterated Shanks
transformation, we get $M_{\rm Shanks}=1.25503$, which differs from the exact
numerical value above by $0.03\%$.

\section{Conclusions}\label{s8}
We have extended the strong-coupling treatment of the massless
$\cal{PT}$-symmetric $i\phi^3$ theory in two ways: For the ground-state energy
we evaluated $dE/dg$ (the negative logarithmic derivative of the partition
function) in $D=1$ to ninth order using the expansions of $G_1(x)$, $G_2(x;x)$,
and $G_3(x;x;x)$. The lattice calculation, enhanced with Richardson extrapolation,
gives $dE/dg=0.19674\ldots$ at $g=1$, which differs from the exact numerical
value by $0.06\%$. We extended this calculation to spatial dimension $D<6$. The
numerical sequences converge for $D=1$ through $4$. However, complex values begin
to appear at $D=5$, indicating that the system is approaching a critical point.

For the mass-gap calculation, the massless zero-sum identity removes
many connected graphs before their lattice sums are evaluated. The surviving
two-point contributions are Fourier transformed as polynomials in $s=\sin^2(pa
/2)$, and the infrared inverse propagator gives the mass estimate. The analytic
result up to three internal lines verifies the construction and the calculation up
to six lines gives five continuum approximants. The iterated Shanks transform
gives $M=1.25503$, which differs from the numerical Schr\"odinger result by
$0.03\%$.

Finally, the graph count up to nine internal lines reveals the scale of the
remaining calculation: In the massless two-point function, $52\,141$ of $393\,830$ inequivalent graphs survive at ninth order. 
This result and the reproducible graph-generation framework developed in this 
work~\cite{CodeRepo} provide a route to extending the strong-coupling series 
to even higher orders. Further tests of the infrared single-pole assumption will 
be needed to extend the mass-gap calculation to higher dimension, where 
the lattice kernel and continuum extrapolation may change.

\section*{Data and Code Availability}

The source code, algorithm documentation and the
strong-coupling expansions of $G_1$, $G_2$, and $G_3$ through
ninth order are available on GitHub~\cite{CodeRepo}.

\section*{AI Use Disclosure}
We used GPT-5.4 and GPT-6 Astra (OpenAI) to assist in
developing the code for the automated graphical expansion. The code and results were verified by the authors.

\acknowledgments
CMB thanks the Simons Foundation for partial financial support.
We used Delta at NCSA (NSF award OAC-2005572) through ACCESS allocation
CIS251366~\cite{Boerner2023}. ACCESS is supported by NSF grants \#2138259,
\#2138286, \#2138307, \#2137603, and \#2138296. We also used resources of
the Argonne Leadership Computing Facility, a U.S.\ Department of Energy
Office of Science User Facility operated under Contract No.~DE-AC02-06CH11357.

\appendix

\section{Numerical coefficients}
Below are the 9 numerical coefficients $a_D,\,b_D,\,c_D,\,...,\,i_D$
for $D=2$, 3, 4 and 5. For $D=2$:
\begin{align}
a_2&= 2.12582\dots,\qquad b_2 = 3.75566\dots,\nonumber\\
c_2 &= 6.33255\dots,\qquad d_2 = 11.31689\dots,\nonumber\\
e_2 &=22.73056\dots,\qquad f_2 = 50.76101\dots,\nonumber\\
g_2 &= 120.71456\dots,\qquad h_2 = 295.74154\dots,\nonumber\\
i_2 &= 734.767592\dots\,.
\end{align}

For $D=3$:
\begin{align}
a_3&= 3.18874\dots,\qquad b_3=7.60291\dots,\nonumber\\
c_3 &=16.47237\dots,\qquad d_3=37.32453\dots,\nonumber\\
e_3 &=97.45174\dots,\qquad f_3=295.83025\dots,\nonumber\\
g_3 &= 996.90441\dots,\qquad h_3=3571.52224\dots,\nonumber \\
i_3 &=13263.02021\dots\,.
\end{align}

For $D=4$:
\begin{align}
a_4 &=4.25165\dots,\qquad b_4=12.76309\dots,\nonumber\\
c_4 &=33.30577\dots,\qquad d_4=88.53758\dots,\nonumber\\
e_4 &=273.07767\dots,\qquad f_4=1005.98268\dots,\nonumber\\
g_4 &=4208.23195\dots,\qquad h_4=19012.82163\dots,\nonumber\\
i_4 &=90203.35624\dots\,.
\end{align}

For $D=5$:
\begin{align}
a_5 &=5.31457\dots,\qquad b_5=19.23622\dots,\nonumber\\
c_5 &=58.36618\dots,\qquad d_5=175.28766\dots,\nonumber\\
e_5 &=610.17593\dots,\qquad f_5=2589.61658\dots,\nonumber\\
g_5 &=12685.50481\dots,\qquad h_5=67742.04189\dots,\nonumber\\
i_5 &=382751.06239\dots\,.
\end{align}

\end{document}